%% file: main_arxive.tex
\documentclass[11pt]{article}
\usepackage[T1]{fontenc}
\usepackage{lmodern}
\usepackage[margin=1in]{geometry}
\usepackage{amsmath,amssymb,amsthm,mathtools}
\usepackage{thmtools,thm-restate}
\usepackage{xcolor,mathrsfs}
\usepackage{commath}
\usepackage{thmtools}
\usepackage{thm-restate}
\usepackage[hidelinks]{hyperref}
\usepackage{varioref}
\usepackage{cleveref}

\allowdisplaybreaks

\input{grib_defs.tex}
\highlightchangesfalse

\newtheorem{theorem}{Theorem}
\newtheorem{lemma}{Lemma}

\theoremstyle{remark}
\newtheorem{remark}{Remark}
\newtheorem{example}{Example}

\title{Counting in Delta-Modular Polyhedra: A Linear-in-Delta Algorithm}
\author{{\small N.Y. Kasyanov, D.V. Gribanov, D.S. Malyshev}}
\date{}

\begin{document}
\maketitle

\begin{abstract}
    \input{abstract}

\end{abstract}

\input{text}

\input{declarations}

\bibliographystyle{plain}
\bibliography{grib_biblio}

\end{document}

%% file: grib_defs.tex
\DeclareMathOperator{\RR}{\mathbb{R}}

\DeclareMathOperator{\QQ}{\mathbb{Q}}

\DeclareMathOperator{\ZZ}{\mathbb{Z}}

\DeclareMathOperator{\BB}{\mathbb{B}}

\DeclareMathOperator{\GC}{\mathcal{G}}

\DeclareMathOperator{\NC}{\mathcal{N}}

\DeclareMathOperator{\PC}{\mathcal{P}}

\DeclareMathOperator{\MC}{\mathcal{M}}
\DeclareMathOperator{\AC}{\mathcal{A}}

\DeclareMathOperator{\IC}{\mathcal{I}}
\DeclareMathOperator{\CCal}{\mathcal{C}}
\DeclareMathOperator{\QC}{\mathcal{Q}}

\DeclareMathOperator{\rank}{rank}
\DeclareMathOperator{\cone}{cone.\!hull}

\DeclareMathOperator{\vertex}{vert}

\DeclareMathOperator{\size}{size}
\DeclareMathOperator{\inputsize}{input\:size}
\DeclareMathOperator{\poly}{poly}

\DeclareMathOperator{\volume}{vol}
\DeclareMathOperator{\diag}{diag}

\DeclareMathOperator{\toddp}{td}

\DeclareMathOperator{\order}{ord}

\newcommand*{\intint}[2][1]{\left\{#1,\, \dots,\, #2\right\}}

\newif\ifhighlightchanges
\highlightchangestrue
\newcommand{\gribHighlightColor}[1]{\ifhighlightchanges\color{#1}\fi}

\DeclareMathOperator{\image}{Im}

\newcommand\restr[2]{{
  \left.\kern-\nulldelimiterspace 
  #1 
  \vphantom{\big|} 
  \right|_{#2} 
  }}

%% file: abstract.tex

We present an algorithm for counting integer points in rational polytopes.
Its arithmetic complexity is linear in $\Delta$, the maximum absolute value
of a full-rank minor of the integer constraint matrix $A$.
For a simple $n$-dimensional polytope with $m$ facets and $\nu$ vertices,
the algorithm uses $O(\nu n(m+\Delta))$ arithmetic operations.
By Brion's theorem, each vertex $v$ contributes the constant term in the
Laurent expansion at zero of the exponential generating function of its tangent cone.
We compute this term directly in $O(n^2+n\delta_v)$ arithmetic operations,
where $\delta_v$ is the absolute value of the determinant of the submatrix
formed by the $n$ rows of $A$ active at $v$.

For general polytopes, we obtain a bound of $O(n)^{n/2}m\Delta$ operations
that is independent of the number of vertices. We also consider polytopes
defined by systems in standard form $Ax=b,\, x\geq0$,
where $A\in\ZZ^{k\times n}$ has rank $k$.
For fixed $k$, we can count the integer points in $O(n^{k+1}\Delta)$
arithmetic operations.
We derive additional bounds for sparse systems of inequalities.

Our dynamic program packs vectors of scaled Taylor coefficients into
integers so that a single multiplication computes their convolution.
The bit lengths of all intermediate results are polynomial in the input size.

%% file: text.tex
\section{Introduction}

Let $\AC = \{x\in\RR^n:Ax\leq b\}$, where $A\in\ZZ^{n\times n}$ is nonsingular and $b\in\ZZ^n$.
Then $\AC$ is an \emph{affine} simplicial cone, that is, a translate of a simplicial cone with its apex at the origin.
Indeed, by introducing slack variables, we obtain $\AC = v + \cone(- A^{-1})$, where $v = A^{-1} b$.

Let $\Delta = \abs{\det A}$ and $A^*=\Delta \cdot A^{-1}$, and let $h_1,\ldots,h_n$ be the columns of $A^*$.
Assume that we are given a vector $c\in\ZZ^n$ such that $\langle c,h_i\rangle \neq 0$ for all
$i \in \intint n$. We call such a vector a \emph{common vector for $\AC$}.

Consider the univariate exponential series
\begin{equation}\label{eq:cone_exp_series}
    f(\AC,c;\tau)
    =
    \sum_{x\in\AC\cap\ZZ^n} e^{\tau\langle c,x\rangle}.
\end{equation}
Our main result is the following arithmetic complexity bound.

\begin{restatable}{theorem}{taylorarithmetic}
\label{thm:taylor-dynamic}
Given $A$, $b$, and $c$, we can compute the constant term $[\tau^0]f(\AC,c;\tau)$ of the Laurent expansion at $\tau=0$ in $O(n^2+n\Delta)$ arithmetic operations on rational numbers whose bit lengths are polynomial in the binary encoding length of $(A,b,c)$.
\end{restatable}

To compare our bound with earlier results, let $\chi=\max_{i}\abs{\langle c,h_i\rangle}$.
The algorithm of~\cite[Theorem~5]{Counting_FPT_Delta_corrected} computes
an explicit exponential representation of \eqref{eq:cone_exp_series} in
$O(\Delta^3 n^2\chi\log\Delta)$ arithmetic operations.
The coset-based algorithm of~\cite{SparseILP_Gribanov} improves this bound to $O(\Delta^2 n^2\chi)$.
Our algorithm computes only the constant term of $f(\AC,c;\tau)$.
The bound of $O(n^2+n\Delta)$ in \Cref{thm:taylor-dynamic} is independent of $\chi$, which typically far exceed $n$. However, intermediate bit lengths may depend on $\chi$, but remain polynomial in the input size.


\subsection{Motivation: Counting Integer Points}\label{sec:motivation}

Let $\PC = \left\{x\in\RR^n \colon Ax\leq b\right\}$ be an $n$-dimensional polytope,
where $A\in\ZZ^{m\times n}$ and $b\in\QQ^m$. We assume that the description $Ax\leq b$ is irredundant, so each inequality defines a distinct facet of $\PC$ and $\PC$ has exactly $m$ facets.
For a rectangular matrix $A$, we use $\Delta$ to denote the maximum absolute value of a full-rank minor of $A$. Let $\nu$ denote the number of vertices of $\PC$.

\begin{remark}\label{rm:simple-perturbation}
    We may also assume that $\PC$ is simple. Indeed, we can replace $b$ by a vector $b' \in \QQ^m$ so that the resulting polytope is simple and has the same integer points as $\PC$. Computing such a vector takes polynomial time and requires only $O(m)$ arithmetic operations~\cite[Remark~3]{SparseILP_Gribanov}.
\end{remark}





For each vertex $v$ of $\PC$, define
\[
    \IC_v = \left\{ i\in \intint m \colon A_{i} v = b_i \right\},
    \qquad
    \CCal_v=\left\{x\in\RR^n \colon A_{\IC_v}x \leq b_{\IC_v}\right\},
\]
where $A_i$ denotes the $i$-th row of $A$, $A_{\IC_v}$ is the submatrix of $A$
formed by the rows indexed by $\IC_v$, and $b_{\IC_v}$ is the corresponding
subvector of $b$.

The polyhedron $\CCal_v$ is called the \emph{tangent cone of $\PC$ at $v$}.
For a vector $c$ common to all these cones, Brion's theorem~\cite{Brion} gives
\[
    f(\PC,c;\tau)
    =
    \sum_{v\in\vertex(\PC)}
    f(\CCal_v,c;\tau).
\]
Since $\PC$ is bounded, its generating function is a finite sum.
Its value at $\tau=0$ is $\abs{\PC\cap\ZZ^n}$. Consequently,
\[
    \abs{\PC\cap\ZZ^n}
    =
    \sum_{v\in\vertex(\PC)}
    [\tau^0]f(\CCal_v,c;\tau).
\]

Since $\PC$ is simple, each $\CCal_v$ is an affine simplicial cone.
Applying \Cref{thm:taylor-dynamic} to each cone with
$\delta_v=\abs{\det A_{\IC_v}}$ gives the following result.
\begin{theorem}\label{thm:main_counting}
    Given $A$ and $b$, we can compute $\abs{\PC \cap \ZZ^n}$ in
    \begin{equation*}
        O\left(n\sum_{v\in\vertex(\PC)}\delta_v+\nu mn\right)
    \end{equation*}
    arithmetic operations on rational numbers whose bit lengths are polynomial in the input size.
    If the active sets $\IC_v$ are given for all vertices, the bound improves to
    \begin{equation*}
        O\!\left(n\sum_{v\in\vertex(\PC)}\delta_v+\nu n^2\right).
    \end{equation*}
\end{theorem}

\begin{remark}\label{rm:main_counting}
    To apply \Cref{thm:taylor-dynamic}, we first enumerate the vertices of $\PC$ unless their active sets are given. We then find a vector $c \in \ZZ^n$ common to all the cones $\CCal_v$.

    The algorithm of Avis and Fukuda~\cite{AvisFukuda} enumerates the vertices
    of a simple polyhedron in $O(\nu mn)$ arithmetic operations.
    The algorithm of~\cite{HyperAvoiding_NonHomo} finds a common vector $c$
    in $O(\nu n^2)$ operations. Combining these estimates with the cost
    of $O(n^2+n\delta_v)$ per cone and using $m\geq n$, we obtain the stated bounds.



\end{remark}

\noindent\textbf{Comparison with previous results.} \Cref{thm:main_counting} gives the first algorithm whose arithmetic complexity is polynomial in $(\nu,n,\Delta)$ and linear in $\Delta$. It improves on the bound of $O(\nu^2 n^3 \Delta^3)$ arithmetic operations obtained in~\cite{HyperAvoiding_NonHomo,SparseILP_Gribanov}.

For fixed $n$, Barvinok's algorithm and its variants~\cite{BarvPom,Barv_Original,OnBarvinoksAlg_Dyer} yield a bound that is polynomial in $(\nu,\log\Delta)$. More precisely, the number of arithmetic operations is bounded by
\begin{equation}\label{eq:barvinok-complexity-general}
    \sum_{v\in\vertex(\PC)}(2+\log\delta_v)^{O(n\log n)}.
\end{equation}
This bound assumes that the vertices of $\PC$ are known in advance. For an overview of these methods and their generalizations, see~\cite{continuous_discretely,AlgebracILP,counting_Lasserre_book}.




\subsection{Algorithmic Consequences}\label{sec:applications}

We apply \Cref{thm:main_counting} to three counting problems previously studied in separate papers.
\begin{itemize}
    \item Counting integer points in general polytopes defined by $Ax\leq b$.
    \item Counting integer points in such polytopes when $A$ is sparse.
    \item Counting integer solutions of $Ax=b,\,x\geq0$, with the number of independent equations as a parameter.
\end{itemize}
In each case, we express the complexity in terms of the maximum absolute value of a full-rank minor of $A$ or of an entry of $A$.

\subsubsection{General Bound for \texorpdfstring{$\Delta$}{Delta}-Modular Polyhedra}
\label{sec:general-counting-bound}

Applying \cite[Corollary~20]{DeltaVertices_Grib} to the normal cones
of $\PC$, we obtain
\begin{equation}\label{eq:determinant-sum-bound}
    \sum_{v\in\vertex(\PC)}\delta_v
    \leq n! \Delta \volume(\BB_2^n)
    =O(n)^{n/2}\Delta,
\end{equation}
where $\BB_2^n$ is the Euclidean unit ball. Since $\delta_v\geq1$,
we also have $\nu\leq\sum_v\delta_v$.
Together with \Cref{thm:main_counting}, this estimate implies the
following theorem.

\begin{theorem}\label{thm:general-counting}
    Given $A$ and $b$, we can compute $\abs{\PC\cap\ZZ^n}$ in
    \begin{equation*}
        O(n)^{n/2} m \Delta
    \end{equation*}
    arithmetic operations on rational numbers whose bit lengths are polynomial
    in the input size.
    If $\PC$ is simple and the active sets $\IC_v$ are given for all vertices,
    we can count the integer points in
    $O(n)^{n/2}\Delta$ arithmetic operations.
\end{theorem}



\noindent\textbf{Comparison with previous results.} For this comparison, assume that the vertices of the input polytope are given.
\Cref{thm:general-counting} improves on the previous bound of
$O(n)^n\Delta^4$ in terms of $n$ and $\Delta$
obtained in~\cite[Theorem~7]{DeltaVertices_Grib}.

To compare this result with Barvinok's algorithm, we apply
McMullen's upper bound theorem~\cite{MaxFacesTh} to the polar polytope.
This gives $\nu=O(m)^{n/2}$. Since $\delta_v\leq\Delta$ for every vertex $v$,
the sum in \eqref{eq:barvinok-complexity-general} is at most
$\nu(2+\log\Delta)^{O(n\log n)}$. Substituting first McMullen's bound
and then the bound $\nu\leq O(n)^{n/2}\Delta$ from
\eqref{eq:determinant-sum-bound}, we obtain, respectively,
\begin{gather*}
    O(m)^{n/2}(2+\log\Delta)^{O(n\log n)},\\
    O(n)^{n/2}\Delta(2+\log\Delta)^{O(n\log n)}.
\end{gather*}
Note that the first bound is polynomial for fixed $n$. For moderate values of $\Delta$, \Cref{thm:general-counting} improves on both bounds. For example, when $\Delta = O(n)^n$, the bound in \Cref{thm:general-counting} becomes $2^{O(n \log n)}$, whereas both bounds for Barvinok's algorithm contain a factor of $2^{O(n \log^2 n)}$.


\subsubsection{Polyhedra with Sparse Constraint Matrices}
\label{sec:sparse-counting}

Let $\PC=\{x\in\RR^n\colon Ax\leq b\}$ be a full-dimensional polytope,
where $A \in \ZZ^{m\times n}$, $\rank(A) = n$, and $b\in\QQ^m$.
Let $\Delta_1=\max_{i,j}\abs{a_{ij}}$. Assume that every row of $A$ contains at most $s$ nonzero entries or that every column does.\footnote{It suffices to assume that each $n\times n$ submatrix of $A$ has at most $s$ nonzero entries in each row or in each column.}
Retaining the determinant factors in the proof of
\cite[Lemma~4]{SparseILP_Gribanov} yields the estimate
\begin{equation}\label{eq:sparse-determinant-sum}
    \sum_{v\in\vertex(\PC)}\delta_v\leq(2s\Delta_1)^n.
\end{equation}
Combining this estimate with \Cref{thm:main_counting} gives the following result.

\begin{theorem}\label{thm:sparse-counting}
    Under these assumptions, we can compute $\abs{\PC\cap\ZZ^n}$ in
    \[
        (2s\Delta_1)^n \cdot O(n^2 + nm)
    \]
    arithmetic operations on rational numbers whose bit lengths are polynomial
    in the input size.
\end{theorem}

\begin{proof}
We first prove \eqref{eq:sparse-determinant-sum}.
Let $\BB$ be the unit $\ell_1$-ball in the row-sparse case and the unit $\ell_\infty$-ball in the column-sparse case.
By \cite[Lemma~3, Eqs.~(29)--(30)]{SparseILP_Gribanov}, we have
\[
    \volume(\NC_v\cap \BB)
    \geq\frac{\delta_v}{(2s\Delta_1)^n}\volume(\BB),
\]
where $\NC_v$ denotes the normal cone of $\PC$ at $v$.
The normal cones have pairwise disjoint interiors, so summing this
inequality over all vertices proves \eqref{eq:sparse-determinant-sum}.

Let $S=\sum_v\delta_v$. Using $\nu\leq S$ and
\eqref{eq:sparse-determinant-sum} in \Cref{thm:main_counting}, we obtain
the bound
\[
    O(n^2S+\nu mn)
    =(2s\Delta_1)^n\cdot O(n^2+nm).
\]
\end{proof}

\noindent\textbf{Comparison with previous results.} Gribanov et al.~\cite{SparseILP_Gribanov} obtained the bound
\[
    O\left(4^n s^{7n/2}\Delta_1^{5n}\right) \cdot \poly(\inputsize).
\]
\Cref{thm:sparse-counting} improves the dependence on both $s$ and $\Delta_1$.

\subsubsection{Systems of Bounded Codimension in Standard Form}
\label{sec:standard-counting}

Consider a bounded polyhedron in standard form
\[
    \PC=\left\{x\in\RR_{\geq0}^n\colon Ax=b\right\},
    \qquad A\in\ZZ^{k\times n},\quad b\in\ZZ^k,
    \quad\rank A=k,
\]
where $1\leq k \leq n$. The affine space defined by $Ax=b$ has dimension
$d=n-k$ and codimension $k$. Let $\Delta$ be the maximum absolute value
of a $k\times k$ minor of $A$.


\begin{theorem}\label{thm:standard-counting}
    After polynomial-time preprocessing of $A$ and $b$, we can compute
    $\abs{\PC\cap\ZZ^n}$ in
    \[
        O\!\left(d\binom{n}{k}(\Delta + n)\right)
    \]
    arithmetic operations on rational numbers whose bit lengths are polynomial
    in the input size.
\end{theorem}

\begin{proof}
The polynomial-time procedure in~\cite[Remark~1 and Lemma~5]{OnCanonicalProblems_Grib}
either certifies that $Ax=b$ has no integer solution or transforms
$\PC$ into a bounded polyhedron
\[
    \QC=\left\{y\in\RR^d\colon\widehat A y\leq\widehat b\right\},
    \qquad \widehat A\in\ZZ^{n\times d},\quad
    \widehat b\in\ZZ^n,
\]
where $\rank\widehat A=d$ and $\Delta(\widehat A)\leq\Delta$.
The transformation induces a bijection between
$\PC\cap\ZZ^n$ and $\QC\cap\ZZ^d$.


By \Cref{rm:simple-perturbation}, we may assume that $\QC$ is simple. If $\QC$ is nonempty, we may also assume that it is full-dimensional and that every inequality in $\widehat A y\leq\widehat b$ defines a facet. Since $\QC$ is described by at most $n$ inequalities, it has at most $\binom{n}{d}=\binom{n}{k}$ vertices. Applying \Cref{thm:main_counting} in dimension $d$ gives the desired bound.
\end{proof}

Let $\Delta_1=\max_{i,j}\abs{A_{ij}}$. By Hadamard's inequality, the bound in \Cref{thm:standard-counting} becomes
\[
    O\left(d \binom{n}{k} (k^{k/2}\Delta_1^k + n)\right)
    =n^{k+1} O(\Delta_1/\sqrt{k})^k + n^2 O(n/k)^{k}.
\]
For fixed $k$, the complexity bound in \Cref{thm:standard-counting} (modulo polynomial-time preprocessing) simplifies to
\[
    O\left(n^{k+1}\Delta\right) = O\left(n^{k+1} \Delta_1^k\right).
\]

\noindent\textbf{Comparison with previous results.}
The bounds in~\cite[Corollary~2]{SparseILP_Gribanov}
and~\cite[Section~1.2.3]{HyperAvoiding_NonHomo} are, respectively,
\[
    \binom{n}{k}^2 d^4\Delta^3
    \qquad\text{and}\qquad
    \binom{n}{k}^2 d^3\Delta^3.
\]
\Cref{thm:standard-counting} improves on both bounds.

Recently Dadush, D\"urr, Hamm, Schmidt, and W\k{e}grzycki~\cite[Theorem~1.1]{Counting_Dadush}
gave an algorithm that uses
\[
    O(n\Delta_1)^k\log(n\Delta_1)
    \log\bigl(n\Delta_1 \|b\|_\infty\bigr)
\]
arithmetic operations.
For fixed $k$, their bound has a smaller explicit power of $n$.
Our operation count, however, is independent of $\norm{b}_{\infty}$.\footnote{The bit lengths of the intermediate numbers can still depend polynomially on $\log \norm{b}_{\infty}$.}
Moreover, \Cref{thm:standard-counting} depends on $\Delta$ itself, which can be much smaller than the upper bound given by Hadamard's inequality.
Even after we apply that inequality, the factor involving $\Delta_1$ in our bound is $O(\Delta_1/\sqrt{k})^k$, compared with $\Delta_1^k$ in their bound.
Thus, the smaller power of $n$ in the bound of Dadush et al.\ can be offset by the dependence on the right-hand side or by a large gap between $\Delta$ and Hadamard's bound.

For example, the counting version of the unbounded Subset Sum problem asks for the number of solutions of
\[
    \begin{cases}
        w_1x_1+\cdots+w_nx_n=W,\\
        x \in \ZZ_{\geq 0}^n,
    \end{cases}
    \qquad
    \text{where $W,w_1,\ldots,w_n \in \ZZ_{>0}$.}
\]
Here $k=1$ and $\Delta=w_{\max}=\max_i w_i$, so
\Cref{thm:standard-counting} gives a bound of $O(n^2w_{\max})$ arithmetic
operations after polynomial-time preprocessing. This improves on the
$O(n^5 w_{\max}^3)$ bound in~\cite[Section~1.2.3]{HyperAvoiding_NonHomo} and the $\tilde O(n^3 w_{\max}^2)$ bound of Tang, Xin, and Zhang~\cite{AardalLenstraDenumerants_TangXinZhang}.
The algorithm of Dadush et al.~\cite[Theorem~1.1]{Counting_Dadush} uses $O(n w_{\max} \cdot \log (n w_{\max}) \cdot \log (n w_{\max} W))$ operations. Their bound is better, for example, when $W \leq 2^{n}$ and $w_{\max} = n^{O(1)}$.

The method of Tang, Xin, and Zhang~\cite{AardalLenstraDenumerants_TangXinZhang} also applies when all but a fixed number of the weights $w_i$ are bounded.
Their quasipolynomial algorithm can use the Aardal--Lenstra representation of the weights, which can substantially reduce the values of the parameters in its complexity bound.





\section{Preliminaries}\label{sec:preliminaries}

\subsection{Computational Model}\label{sec:computational-model}

We measure the input size by its binary encoding length.
Following~\cite[Section~4.1]{KorteBook}, we define the encoding length of an integer $z\in\ZZ$ by
\[
    \size(z)=1+\left\lceil\log_2(\abs{z}+1)\right\rceil.
\]
We represent a rational number $r=p/q$ by coprime integers $p$ and $q$ with
$q>0$. Its encoding length is
\[
    \size(r)=\size(p)+\size(q).
\]
For a matrix $A=(a_{ij})$ with $m$ rows and $n$ columns, we set
\[
    \size(A)=\size(m)+\size(n)
    +\sum_{i=1}^{m}\sum_{j=1}^{n}\size(a_{ij}).
\]
We treat vectors as single-column matrices.
We write $\inputsize$ for the sum of the encoding lengths of all input objects.
For the integer-point counting problem in \Cref{sec:motivation},
we have $\inputsize=\size(A)+\size(b)$.
For the constant-term problem in~\Cref{thm:taylor-dynamic},
we have $\inputsize=\size(A)+\size(b)+\size(c)$.

We use the word-RAM model with a word length of
$P(\inputsize)$ bits, where $P$ is a sufficiently large fixed
polynomial, chosen independently of the particular input.
Every number used by an algorithm, including each intermediate result,
must fit in one word. We assume that exact addition, subtraction,
multiplication, and division of rational numbers of this size each take $O(1)$ time.
For integers $a$ and $b>0$, integer division returns the quotient
$\lfloor a/b\rfloor$ in $O(1)$ time.
Comparisons and memory accesses also take $O(1)$ time.
Unless stated otherwise, our complexity bounds count operations
in this model. We call them \emph{arithmetic operations}
or simply \emph{operations}.

\subsection{Vectorized Operations}\label{sec:vectorized-operations}

The polynomial word length allows us to pack an entire vector of integers
into a single integer and perform arithmetic on the packed representation.

\begin{example}\label{ex:integer-vector-packing}
Let $x=(x_0,\ldots,x_{\ell-1})$ be an integer vector.
Its entries may be positive, negative, or zero.
Choose an odd integer base $B\geq3$ such that $\abs{x_i}<B/2$ for every $i$.
We encode $x$ as
\[
    X=\sum_{i=0}^{\ell-1}x_iB^i,\qquad \abs{X}<B^\ell/2.
\]
For example, in base $11$, the vector $(2,-3,1)$ is encoded as $2-3\cdot11+11^2=90$.
The first coordinate is the unique residue of $X$
modulo $B$ in $[-(B-1)/2,(B-1)/2]$. Replacing $X$ by
$(X-x_0)/B$ and repeating recovers the remaining coordinates.
Packing by Horner's rule and unpacking by this procedure each
take $O(\ell)$ operations.
\end{example}

The packed integer has $O(\ell\log B)$ bits. In the constructions
below, both $\ell$ and $\log B$ are polynomially bounded in
$\inputsize$. Hence, we can choose the word length so that every packed
integer fits in a single word, as does every intermediate result.
Arithmetic on these integers then takes $O(1)$ time per operation.

Suppose that $X$ and $Y$ encode the vectors $x$ and $y$ in the same base $B$.
If $\abs{x_i+y_i}<B/2$ for every $i$, then $X+Y$ encodes their coordinatewise sum.
Thus, a single integer addition suffices to add two packed vectors.
This constant-time bound assumes that both the inputs and the output are packed.
We use this principle below for convolution and integer matrix transformations.

\subsubsection{Convolution}\label{sec:vectorized-convolution}

Let $\alpha,\beta\in\ZZ^n$ be sequences indexed by $0,\ldots,n-1$.
Their convolution $\gamma=\alpha\star\beta$ is defined by
\[
    \gamma_k=\sum_{\substack{i+j=k\\0\leq i,j<n}}\alpha_i\beta_j,
    \qquad 0\leq k\leq 2n-2.
\]

\begin{lemma}\label{lem:vectorized-convolution}
    The convolution of two integer sequences of length $n$ can be computed in
    $O(n)$ operations. Packing the inputs and unpacking the output
    take $O(n)$ operations in total. Once the inputs are packed as in
    the proof below, a single multiplication yields the packed output.
\end{lemma}
\begin{proof}
    Set $M=\max\left\{1,n\|\alpha\|_\infty\|\beta\|_\infty\right\}$ and
    $B=2M+1$. By Horner's rule, the packed integers
    \[
        U=\sum_{i=0}^{n-1}\alpha_iB^i,
        \qquad V=\sum_{i=0}^{n-1}\beta_iB^i
    \]
    can be computed in $O(n)$ operations. Their product satisfies
    \[
        T=UV=\sum_{k=0}^{2n-2}\gamma_kB^k,
        \qquad \abs{\gamma_k}\leq M.
    \]
    To recover the coefficients, repeat the following procedure $2n-1$ times.
    Set $q=\lfloor(T+M)/B\rfloor$, output $T-Bq$, and replace $T$ by $q$.
    This procedure takes $O(n)$ operations and works for negative coefficients as well.
    All intermediate integers have $O(nL)$ bits, where $L$ is the total encoding length of the
    input sequences.
\end{proof}

\subsubsection{Computing an Integer Diagonal Form}\label{sec:vectorized-diagonal}

A square integer matrix is called \emph{unimodular} if its
determinant is $\pm1$, or, equivalently, if its inverse is integral.
For every square matrix $A\in\ZZ^{n\times n}$ of rank $r$, there exist
unimodular matrices $P,Q\in\ZZ^{n\times n}$ such that
\begin{equation}\label{eq:diagonal-decomposition}
    S=PAQ=\diag(s_1,\ldots,s_r,0,\ldots,0)\in\ZZ^{n\times n},
\end{equation}
where $s_i>0$. We call $S$ a \emph{diagonal form} of $A$ and refer to
$P$ and $Q$ as its \emph{unimodular multipliers}.

If we also require $s_i\mid s_{i+1}$ for $1\leq i<r$, then $S$ is unique.
It is called the \emph{Smith normal form} (SNF) of $A$~\cite{StorjohannDoc}.
Algorithms for computing the SNF and its unimodular multipliers for
nonsingular square integer matrices are discussed
in~\cite{FastPSQDecomp,StorjohannDoc}.
In this work, any diagonal form suffices.
We first describe a packed version of the fraction-free elimination algorithm.

\begin{lemma}[Vectorized fraction-free elimination;
    cf.\ {\cite[Sections~II.B and~V]{Bareiss1968}}]
\label{lem:vectorized-elimination}
    Let $A\in\ZZ^{n\times n}$ be nonsingular. The integer
    $\Delta=\abs{\det A}$ and the integer matrix $F=\Delta A^{-1}$
    can be computed deterministically in $O(n^2)$ operations.
    The bit lengths of all intermediate integers are polynomial
    in $\size(A)$. In particular, if $A$ is unimodular, the algorithm
    computes $A^{-1}$.
\end{lemma}
\begin{proof}
    Apply fraction-free Gauss--Jordan elimination~\cite{Bareiss1968} to $(A\mid I)$, packing the rows as in~\Cref{ex:integer-vector-packing}. Let $C=(c_{ij})$ be the current augmented matrix, and let $X_i$ be the packed representation of its $i$-th row.
    At step $k$, set $p=c_{kk}$ and let $d$ be the previous pivot. Initially, $d=1$. If $p=0$, swap row $k$ of the augmented matrix with a row $i>k$ such that $c_{ik}\ne0$. Such a row exists because $A$ is nonsingular. After the swap, reset $p=c_{kk}$.
    Update the nonpivot rows by
    \[
        X_i\gets\frac{pX_i-c_{ik}X_k}{d},\qquad i\ne k.
    \]
    Each division is exact in every coordinate, so it is also exact for the packed integers. Leave row $k$ unchanged during this step and then set $d\gets p$.
    The final augmented matrix is $(\lambda I\mid\lambda A^{-1})$, where $\abs{\lambda}=\Delta$. Multiplying its right block by $\operatorname{sgn}(\lambda)$ gives $F$.

    Indeed, let $p_k$ be the pivot at step $k$ and set $p_0=1$.
    At step $k$, column $k$ becomes $p_ke_k$. The update scales each of the $n-1$ nonpivot rows by $p_k/p_{k-1}$. Hence, each earlier column
    changes from $p_{k-1}e_j$ to $p_ke_j$. Thus, the final left block is $\lambda I$ with $\lambda=p_n$.
    Row additions and swaps preserve the absolute value of the
    determinant, so
    \[
        \abs{\lambda}^n
        =\Delta\prod_{k=1}^n\left|\frac{p_k}{p_{k-1}}\right|^{n-1}
        =\Delta\abs{\lambda}^{n-1},
    \]
    which gives $\abs{\lambda}=\Delta$.

    Each packed row update takes $O(1)$ operations. Each of the
    $n$ elimination steps updates $O(n)$ rows and examines at most
    $n$ entries to find a nonzero pivot. Individual entries are
    extracted in $O(1)$ operations using precomputed powers of
    the packing base. Thus, elimination, packing, and unpacking each
    require $O(n^2)$ operations.
    The matrix entries produced by elimination are signed minors
    of $(A\mid I)$. Hadamard's inequality therefore gives
    polynomial encoding lengths for these entries and the update
    numerators, so a packing base of polynomial encoding length
    suffices throughout.
\end{proof}

\begin{lemma}\label{lem:vectorized-diagonal}
    Let $A\in\ZZ^{n\times n}$ be nonsingular, and put
    $\Delta=\abs{\det A}$. A positive diagonal matrix $S$ and
    unimodular matrices $P,Q\in\ZZ^{n\times n}$ satisfying $PAQ=S$
    can be computed deterministically in
    \[
        O(n^2+n\log \Delta)
    \]
    operations. The bit lengths of all intermediate integers
    are polynomial in $\size(A)$.
\end{lemma}
\begin{proof}
    We pack integer vectors as in~\Cref{ex:integer-vector-packing},
    using a sufficiently large odd base $B$. Multiplying a packed column
    by an integer or adding an integer multiple of one packed column to
    another takes $O(1)$ operations. Once the powers of $B$ have been
    precomputed, we can extract individual entries in $O(1)$ operations
    using integer division. When the columns are packed, each corresponding
    row update takes $O(n)$ operations.

    First, compute $\Delta$ and $F=\Delta A^{-1}$ in
    $O(n^2)$ operations by~\Cref{lem:vectorized-elimination}.
    If $\Delta=1$, return
    $S=I$, $P=F$, and $Q=I$. Assume henceforth that $\Delta>1$.

    We now proceed in two stages.

    \emph{1. Triangularization modulo $\Delta$.}
    We transform $F$ to a lower triangular matrix modulo $\Delta$.
    We perform all transformations over the integers and maintain the identity
    $M=UFV$, starting with $M=F$ and $U=V=I$.
    We pack the columns of $M$ and $V$ in $O(n^2)$ operations.
    We need not store $U$, because we can reconstruct it from $U = M V^{-1} F^{-1}$.
    For $0<a<\Delta$ and $0\leq b<\Delta$, the extended
    Euclidean algorithm gives $d=\gcd(a,b)$ and $ua+vb=d$. The matrix
    \[
        E=\begin{pmatrix}u&-b/d\\v&a/d\end{pmatrix}
        \quad\text{satisfies}\quad
        (a,b)E=(d,0),\qquad \det E=1.
    \]
    Thus, $E$ defines a unimodular transformation of two columns,
    and $E^\top$ defines the corresponding transformation of two rows.
    We use residues modulo $\Delta$ only to choose the row and column operations applied to $M$.

    Use row and column swaps to move a nonzero residue in the remaining
    submatrix to the next diagonal position. Apply the column transformations
    above to clear the rest of the row modulo $\Delta$. Let $a$ be the current
    diagonal residue, and let $g=\gcd(a,\Delta)$. If some residue $b$ below
    the diagonal entry is not divisible by $g$, apply the corresponding row
    transformation and clear the row again. This row transformation
    replaces $g$ by $\gcd(g,b)\leq g/2$.
    Once $g$ divides the entire column, continue with the remaining
    submatrix. Later transformations preserve this divisibility.

    At the end of this stage, $M$ is lower triangular modulo $\Delta$, and
    $g_i=\gcd(M_{ii},\Delta)$ divides every entry of column $i$.
    Put $s_i=\Delta/g_i$. If the diagonal residue is zero, then
    $g_i=\Delta$ and $s_i=1$.
    Consider the homomorphism
    \[
        \varphi\colon\ZZ^n\longrightarrow(\ZZ/\Delta\ZZ)^n,
        \qquad \varphi(x)=Mx\bmod\Delta.
    \]
    Examining the rows in order, we see that
    \[
        Mx\equiv0\pmod\Delta
        \quad\Longleftrightarrow\quad
        x_i\equiv0\pmod{s_i}\quad\text{for all }i.
    \]

    \noindent Since $M=U\Delta A^{-1}V$ and $U$ is unimodular,
    $\varphi(x)=0$ is also equivalent to $A^{-1}Vx\in\ZZ^n$.
    Hence
    \[
        \ker\varphi
        =\diag(s_1,\ldots,s_n)\ZZ^n
        =V^{-1}A\ZZ^n.
    \]
    Since $V$ is unimodular,
    $\abs{\image\varphi}=[\ZZ^n:V^{-1}A\ZZ^n]=\Delta$.
    Consequently,
    \[
        \prod_{i=1}^n s_i=\Delta,
        \qquad
        \sum_{i=1}^n\log s_i=\log\Delta.
    \]

    Each gcd transformation of two rows reduces $g$ by at least a factor of two.
    Thus, column $i$ requires at most $\log_2(\Delta/g_i)=\log_2 s_i$ such
    transformations. Their total cost is therefore $O(n\log\Delta)$.
    There are $O(n+\log\Delta)$ passes that clear a row and check
    its column, each requiring $O(n)$ operations apart from gcds.
    Searching for nonzero entries costs $O(n^2)$ operations in total.
    Each row examined is either selected or found to be zero in the remaining
    submatrix, in which case it is permanently excluded from the search.
    There are at most $n$ row swaps, which also cost $O(n^2)$ operations in total.
    After reducing $b$ modulo $a$, we can compute $d=\gcd(a,b)$ in $O(1+\log(a/d))$ operations. At each diagonal position,
    the logarithmic terms telescope to $O(\log\Delta)$ for both $a$ and $g$,
    since each gcd transformation replaces them by $\gcd(a,b)$ and $\gcd(g,b)$, respectively.
    Thus, triangularization costs
    $O(n^2+n\log\Delta)$ operations.

    \emph{2. Recovering the output.}
    The diagonal form and both unimodular multipliers of $A$
    can now be recovered directly.
    Put $G=\diag(g_1,\ldots,g_n)$ and set
    \[
        P=V^{-1},\qquad Q=FV G^{-1},\qquad
        S=\Delta G^{-1}=\diag(s_1,\ldots,s_n).
    \]
    The matrix $Q$ is integral because $g_i$ divides every entry of column $i$
    of $UFV$ and multiplication by the integer matrix $U^{-1}$ preserves
    this divisibility. Since $AF=\Delta I$, we have $PAQ=S$.
    Moreover, $P$ is unimodular and $\det S=\Delta$, so $Q$ is
    unimodular as well. Since $V$ is unimodular, the algorithm of
    \Cref{lem:vectorized-elimination} computes $V^{-1}$ in
    $O(n^2)$ operations. Each packed column of $FV$ is a linear
    combination of the $n$ packed columns of $F$, so forming $Q$
    and unpacking the output also take $O(n^2)$ operations.

    Finally, the coefficients of the two-by-two transformations
    can be chosen with absolute values at most $\Delta$.
    There are $O(n^2+n\log\Delta)$ such transformations, each
    increasing the largest absolute entry by a factor of at most
    $2\Delta$.
    Together with the encoding-length bound
    in~\Cref{lem:vectorized-elimination} and Hadamard's inequality,
    this gives polynomial encoding lengths for all
    intermediate integers and ensures that a sufficiently large packing
    base can be chosen within the stated bound.
\end{proof}

\section{Proof of the Main Theorem}\label{sec:main_proof}

\subsection{Warm-Up}

We first restate \Cref{thm:taylor-dynamic}.
\taylorarithmetic*

Recall that $\AC = \{x\in\RR^n:Ax\leq b\}$ is an affine simplicial cone,
where $A\in\ZZ^{n\times n}$ is nonsingular, $b\in\ZZ^n$, and $\Delta = \abs{\det A} > 0$.
The vectors $h_1,\ldots,h_n$ are the columns of $A^*=\Delta \cdot A^{-1}$, and $c\in\ZZ^n$ satisfies $\langle c,h_i\rangle \neq 0$ for all $i \in \intint n$.

The assumption that $b$ is integral causes no loss of generality for rational right-hand sides.
Since $Ax$ is integral for every $x\in\ZZ^n$, replacing $b$ by
$\lfloor b\rfloor$ preserves the integer points and their generating function.

Let $P A Q=S$ be a diagonal decomposition of $A$, where $P,Q \in \ZZ^{n \times n}$ are
unimodular and
$S=\diag(s_1,\ldots,s_n)$ with $s_i>0$.

Define the finite abelian group $\GC$ and its elements $g_0,g_1,\ldots,g_n$ by
\[
    \GC = \ZZ^n/S\ZZ^n,
    \qquad
    g_i=Pe_i\bmod S\ZZ^n,
    \qquad
    g_0=Pb\bmod S\ZZ^n,
\]
and let $r_i=\order(g_i)$. Note that $\abs{\GC}=\Delta$.

\subsection{Gomory's Group Formulation}

Following~\cite{Counting_FPT_Delta,Counting_FPT_Delta_corrected,SparseILP_Gribanov}, we reduce the enumeration of integer points in $\AC$ to the enumeration of nonnegative integer solutions of a linear equation over the abelian group $\GC$. We call $\GC$ the \emph{Gomory group} of $\AC$. The corresponding polyhedron is known as the \emph{Gomory corner polyhedron} of $\AC$. R.~Gomory introduced these objects in~\cite{GomoryRelation,GomoryCombinatorialPoly}. For surveys of Gomory's group problem and related problems, see~\cite{GomoryGroupSurvey,HuBook}.

Introducing slack variables, we rewrite the system $Ax\leq b$ for integer $x$ as
\[
\begin{cases}
Ax+y=b\\
x\in\ZZ^n\\
y\in\ZZ_{\geq0}^n.
\end{cases}
\]

\noindent Applying the unimodular change of variables $x=Qx'$, multiplying
the equality by $P$, and using $PAQ=S$, we obtain
\[
\begin{cases}
Sx'+Py=Pb\\
x'\in\ZZ^n\\
y\in\ZZ_{\geq0}^n.
\end{cases}
\]

\noindent Since $x'=S^{-1} P (b-y)$ is integral if and only if
$P(b-y)\in S\ZZ^n$, eliminating $x'$ yields
\[
\begin{cases}
Py\equiv Pb\pmod{S \ZZ^n}\\
y\in\ZZ_{\geq0}^n.
\end{cases}
\]

\noindent In terms of the previously defined elements of $\GC$, the system becomes
\[
\begin{cases}
\displaystyle\sum_{i=1}^n y_i g_i=g_0,\\
y\in\ZZ_{\geq0}^n.
\end{cases}
\]
Each solution $y$ determines a unique integer point in $\AC$, namely
$x=A^{-1}(b-y)$.

For $k\in\{1,\ldots,n\}$ and $g\in \GC$, define
\begin{equation*}
    \MC_k(g)=
    \left\{
    y\in\ZZ_{\geq0}^k \colon
    \sum_{i=1}^k y_i g_i=g
    \right\},
    \qquad
    \widehat f_k(g;\tau)=
    \sum_{y\in \MC_k(g)}
    e^{-\tau\langle c,\sum_{i=1}^k h_i y_i\rangle}.
\end{equation*}


\noindent Substituting $x=A^{-1}(b-y)$ into \eqref{eq:cone_exp_series}, we obtain
\begin{multline}\label{eq:from_hatf_to_f}
    f(\AC,c;\tau) = \sum_{y\in \MC_n(g_0)}
  e^{\tau\langle c,A^{-1}(b-y)\rangle} = \\
e^{\tau\langle c,A^{-1}b\rangle} \sum_{y\in \MC_n(g_0)} e^{-\frac{\tau}{\Delta}\langle c,A^*y\rangle} = \\
e^{\tau\langle c,A^{-1}b\rangle} \cdot \widehat f_n(g_0;\tau/\Delta).
\end{multline}

\noindent For $k=1$, the formula in~\cite[Lemma~2, Eq.~(17)]{SparseILP_Gribanov} gives
\begin{equation}
\label{eq:first-layer}
\widehat f_1(g;\tau)
=
\frac{e^{-\tau\langle c,sh_1\rangle}}
{1-e^{-\tau\langle c,r_1h_1\rangle}},
\quad
\text{where } s=\min\{y_1\in\ZZ_{\geq0}:y_1g_1=g\}.
\end{equation}

\noindent For $k\geq2$, the recurrence is
\begin{equation}
\label{eq:group-recurrence}
\widehat f_k(g;\tau)
=
\frac{1}{1-e^{-\tau\langle c,r_kh_k\rangle}}
\sum_{s=0}^{r_k-1}
e^{-\tau\langle c,sh_k\rangle} \cdot 
\widehat f_{k-1}(g-sg_k;\tau).
\end{equation}

Define the numerator $N_k(g;\tau)$ by
\begin{equation*}
    N_k(g;\tau) = \widehat f_k(g;\tau) \prod_{i=1}^k \left(1-e^{-\tau\langle c,r_i h_i\rangle}\right).
\end{equation*}

\noindent For $k=1$,
equation~\eqref{eq:first-layer} gives
\begin{equation}
\label{eq:numerator-first-layer}
N_1(g;\tau)
=
e^{-\tau\langle c,sh_1\rangle}.
\end{equation}

\noindent For $k\geq2$, fix a coset of $\langle g_k\rangle$ in $\GC$,
choose a representative $g^*$, and write the elements of the coset as
$g^{(j)}=g^*+jg_k$, $j\in\{0,\ldots,r_k-1\}$.
Multiplying \eqref{eq:group-recurrence} by
$\prod_{i=1}^k(1-e^{-\tau\langle c,r_i h_i\rangle})$,
we obtain
\begin{equation}
\label{eq:numerator-representative}
N_k(g^*;\tau)
=
\sum_{s=0}^{r_k-1}
e^{-\tau\langle c,sh_k\rangle} \cdot 
N_{k-1}(g^*-sg_k;\tau).
\end{equation}

\noindent For the remaining elements of the coset, the recurrence from
\cite[proof of Lemma~1]{SparseILP_Gribanov} yields
\begin{multline}\label{eq:coset-recurrence}
    N_k(g^{(j)};\tau) = e^{-\tau\langle c,h_k\rangle} \cdot N_k(g^{(j-1)};\tau) \quad + \\
\left(1-e^{-\tau\langle c,r_kh_k\rangle}\right) \cdot N_{k-1}(g^{(j)};\tau),
\qquad 1\leq j<r_k.
\end{multline}

\subsection{Using Taylor Coefficients to Compute the Constant Term}

\noindent Put $\alpha=\langle c,A^{-1}b\rangle$ and
$\beta_i=r_i\langle c,h_i\rangle/\Delta$.
By \eqref{eq:from_hatf_to_f} and the definition of $N_n$, we have
\begin{equation}
\label{eq:regularized-function}
f(\AC,c;\tau)
=
e^{\alpha\tau}
\frac{N_n(g_0;\tau/\Delta)}
{\prod_{i=1}^n(1-e^{-\beta_i\tau})}
=
\tau^{-n} \cdot R(\tau) \cdot N_n(g_0;\tau/\Delta),
\end{equation}
where
\[
R(\tau)
=
e^{\alpha\tau}
\prod_{i=1}^n\frac{\tau}{1-e^{-\beta_i\tau}}.
\]
Since both $R(\tau)$ and $N_n(g_0;\tau/\Delta)$ are analytic
at $\tau=0$, it follows from \eqref{eq:regularized-function} that
\begin{equation}
\label{eq:constant-term-reduction}
[\tau^0]f(\AC, c;\tau)
=
[\tau^n]\left(R(\tau) \cdot N_n(g_0;\tau/\Delta)\right).
\end{equation}
Thus, computing the constant term of the Laurent expansion
reduces to computing the coefficient of $\tau^n$ in the Taylor
expansion of $R(\tau) \cdot N_n(g_0;\tau/\Delta)$.

Define the Taylor coefficients
$a_{k,m}(g)=[\tau^m]N_k(g;\tau)$.
For each numerator, we retain only the first $n+1$ coefficients in the expansion
\begin{equation}
\label{eq:truncated-numerator}
N_k(g;\tau)
=
\sum_{m=0}^n a_{k,m}(g)\tau^m+O(\tau^{n+1}).
\end{equation}
Taking the coefficient of $\tau^m$ in \eqref{eq:numerator-first-layer},
we obtain
\begin{equation}
\label{eq:taylor-first-layer}
a_{1,m}(g)
=
\frac{\bigl(-\langle c,sh_1\rangle\bigr)^m}{m!},
\qquad 0\leq m\leq n.
\end{equation}

For $k\geq2$, again fix a coset of $\langle g_k\rangle$ in $\GC$ with a representative $g^*$, and write its elements as
$g^{(j)}=g^*+jg_k$, $j\in\{0,\ldots,r_k-1\}$.
Expanding the exponential factors in
\eqref{eq:numerator-representative} and \eqref{eq:coset-recurrence}
in Taylor series at $\tau=0$ and comparing the coefficients of
$\tau^m$, we obtain
\begin{equation}
\label{eq:taylor-representative}
a_{k,m}(g^*)
=
\sum_{s=0}^{r_k-1}\sum_{i=0}^m
\frac{\bigl(-\langle c,sh_k\rangle\bigr)^i}{i!} \cdot 
a_{k-1,m-i}(g^*-sg_k),
\qquad 0\leq m\leq n,
\end{equation}
and
\begin{multline}\label{eq:taylor-coset}
    a_{k,m}(g^{(j)}) = \sum_{i=0}^m
\frac{\bigl(-\langle c,h_k\rangle\bigr)^i}{i!} \cdot
a_{k,m-i}(g^{(j-1)}) \quad- \\
\sum_{i=1}^m \frac{\bigl(-\langle c,r_kh_k\rangle\bigr)^i}{i!} \cdot a_{k-1,m-i}(g^{(j)}),
\qquad
0\leq m\leq n,\; 1\leq j<r_k.
\end{multline}

Consider the function
\[
\prod_{i=1}^n
\frac{\beta_i\tau}{1-e^{-\beta_i\tau}}.
\]
The Taylor coefficients of this function at $\tau=0$ are
polynomials in $\beta_1,\ldots,\beta_n$, known as Todd polynomials.
Writing $\toddp_{\ell}(\beta_1,\ldots,\beta_n)$ for the Todd polynomial
of degree $\ell$, we have
\[
\prod_{i=1}^n
\frac{\beta_i\tau}{1-e^{-\beta_i\tau}}
=
\sum_{\ell\geq0}
\toddp_{\ell}(\beta_1,\ldots,\beta_n)\tau^\ell.
\]
To obtain the coefficients of $R(\tau)$, we multiply this series by the Taylor
series of $e^{\alpha\tau}$ and divide by $\beta_1\cdots\beta_n$. This gives
\begin{equation}
\label{eq:R-coefficients}
R_\ell:=[\tau^\ell]R(\tau)
=
\frac{1}{\beta_1\cdots\beta_n}
\sum_{j=0}^{\ell}
\frac{\alpha^j}{j!}
\toddp_{\ell-j}(\beta_1,\ldots,\beta_n),
\qquad 0\leq\ell\leq n.
\end{equation}
Moreover, the Taylor expansion~\eqref{eq:truncated-numerator} yields
\[
N_n(g_0;\tau/\Delta)
=
\sum_{m=0}^n
\frac{a_{n,m}(g_0)}{\Delta^m}\tau^m
+O(\tau^{n+1}).
\]
Substituting these expansions into
\eqref{eq:constant-term-reduction} and taking the coefficient
of $\tau^n$, we obtain
\begin{equation}
\label{eq:constant-term-formula}
[\tau^0]f(\AC,c;\tau)
=
\sum_{m=0}^n
R_{n-m}\frac{a_{n,m}(g_0)}{\Delta^m}.
\end{equation}

\noindent\textbf{Computational complexity.} The \emph{$k$-th level} consists of the coefficients $a_{k,m}(g)$ for all $m \in \intint[0]{n}$ and $g \in \GC$. We first estimate the cost of computing this level from the preceding one.

Consider a coset of $\langle g_k \rangle$ with a representative $g^*$. By \eqref{eq:taylor-representative}, we can compute the coefficient vector $a_{k,\cdot}(g^*)$ by summing convolutions. Specifically, define the sequences $\alpha^{(s)}$ and $\beta^{(s)}$ by
\begin{equation}\label{eq:conv-taylor-example}
    \alpha_i^{(s)} = \frac{\left( - \langle c, s h_k \rangle \right)^i}{i!},\qquad \beta_i^{(s)} = a_{k-1, i} (g^* - s g_k),\qquad i \in \intint[0]{n}.
\end{equation}

\noindent Let $\gamma^{(s)}$ be their convolution, so that
\begin{equation}\label{eq:convolution-definition}
    \gamma^{(s)} = \alpha^{(s)} \star \beta^{(s)}.
\end{equation}

\noindent Then, by \eqref{eq:taylor-representative},
\begin{equation*}
    a_{k,m}(g^*) = \sum_{s = 0}^{r_k-1} \gamma_m^{(s)}.
\end{equation*}

Thus, computing $a_{k,\cdot}(g^*)$ requires $O(r_k)$ additions of coefficient vectors and $r_k$ calls to the convolution oracle.
By \eqref{eq:taylor-coset}, computing $a_{k,\cdot}(g^{(j)})$ for each remaining element $g^{(j)}$ requires $O(1)$ vector additions and subtractions and two calls to the convolution oracle.
Each coset therefore requires $O(r_k)$ vector operations and calls to the convolution oracle.
Since there are $\Delta/r_k$ cosets, the $k$-th level requires $O(\Delta)$ such operations and calls.

Summing over all levels gives $O(n\Delta)$ vector operations and calls to the convolution oracle.
The coefficients in these recurrences have the form $z_m/m!$ with $z_m\in\ZZ$, so multiplying each vector by $n!$ makes all its entries integral.
Each entry in the dynamic programming table stores the integer vector $(n!a_{k,0}(g),\ldots,n!a_{k,n}(g))$, packed in a common base.
Addition and subtraction operate on entire coefficient vectors, and a single multiplication computes their convolution by~\Cref{lem:vectorized-convolution}.
To restore the common scale, we truncate the result to degree $n$ and divide exactly by $n!$. These two steps take $O(1)$ additional operations.

At the first level, we use $O(n \Delta)$ operations to compute and pack all the coefficient vectors $(n!a_{1,0}(g),\ldots,n!a_{1,n}(g))$.
Unpacking the final coefficient vector $a_{n,\cdot}(g_0)$ takes $O(n)$ operations.
For each $k$, we prepare and pack $n!\alpha^{(1)}$ from \eqref{eq:conv-taylor-example} in $O(n)$ operations.
Starting with the packed vector $n!\alpha^{(0)}=(n!,0,\ldots,0)$, we generate the remaining packed vectors $n!\alpha^{(s)}$, $1\leq s\leq r_k$, by successive truncated convolutions with $\alpha^{(1)}$, restoring the scale $n!$ after each multiplication.
We reuse these vectors for every coset.
Preparing them costs $O(n^2+\sum_k r_k)=O(n^2+n\Delta)$ operations in total.
Thus, the dynamic programming stage takes $O(n^2+n\Delta)$ operations.

We must also account for computing the diagonal form and for evaluating the Todd polynomials and the expressions in
\eqref{eq:R-coefficients} and \eqref{eq:constant-term-formula}.
Computing $\Delta$ and $A^*=\Delta A^{-1}$ takes $O(n^2)$
operations by~\Cref{lem:vectorized-elimination}.
By \Cref{lem:vectorized-diagonal}, we can compute a diagonal form and both
unimodular multipliers in $O(n^2+n\log(2\Delta))$ operations.
By~\cite{FastTodd_XinZhangZhang}, the Todd polynomials of degree at most $n$ can be evaluated at $(\beta_1,\ldots,\beta_n)$ in $O(n^2)$ arithmetic operations.
Evaluating \eqref{eq:R-coefficients} requires a single call to the convolution oracle and takes $O(n^2)$ operations.
Finally, evaluating \eqref{eq:constant-term-formula} requires only $O(n)$ operations.
Since $\log(2\Delta)=O(\Delta)$, the total number of operations is
\[
    O(n^2+n\Delta).
\]



%% file: declarations.tex
\section*{Statements and Declarations}

\subsection*{Competing interests}
The authors declare that they have no competing interests.

\subsection*{Data availability}
The manuscript has no associated data.

\subsection*{Use of artificial intelligence}
The authors obtained the main results of Theorems~\ref{thm:taylor-dynamic}, \ref{thm:main_counting}, \ref{thm:general-counting}, \ref{thm:sparse-counting}, and~\ref{thm:standard-counting} without using AI tools to construct the proofs. AI tools provided substantial assistance in checking the grammar of the manuscript and the correctness of the proofs. They also suggested the vectorization technique, which improved the polynomial factor in the operation count without affecting the main result, namely the linear dependence on $\Delta$. The authors take full responsibility for the content of the paper, its results, and their use of AI tools.